\documentclass[letter]{aa}  

\usepackage{graphicx}
\usepackage{txfonts}
\usepackage{lipsum}
\usepackage{subcaption}         
\usepackage{lscape}             
\usepackage{placeins}           
                                
\begin{document}

   \title{Identifying a large asteroseismic sample of new slowly pulsating B stars from {\it Gaia\/} Data Release 4 and TESS}

%
%
%

\author{S. De Smedt\inst{\ref{KUL}}
\and M. Vanrespaille\inst{\ref{KUL}}
\and C. Aerts\inst{\ref{KUL},\ref{Radboud},\ref{MPIA}}
\and L. Fellay\inst{\ref{KUL}}
\and P. Huijse\inst{\ref{KUL}}
\and J. De Ridder\inst{\ref{KUL}}
\and D. J. Fritzewski\inst{\ref{KUL}}
}

\institute{
Institute of Astronomy, KU Leuven, Celestijnenlaan 200D, 3001 Leuven, Belgium \\ \email{soetkin.desmedt@student.kuleuven.be} \label{KUL} 
\and Department of Astrophysics, IMAPP, Radboud University Nijmegen, PO Box 9010, 6500 GL Nijmegen, The Netherlands\label{Radboud}
\and Max Planck Institute for Astronomy, K\"onigstuhl 17, 69117 Heidelberg, Germany \label{MPIA}
}

\date{Received ?? / Accepted ??}
 
  \abstract
   {Slowly Pulsating B (SPB) stars are massive main-sequence stars pulsating in high-order gravity (g) modes, which probe the near-core conditions. However, population studies of their interior properties are limited by the small number of genuine SPB stars with sufficiently  detected g modes. }
   {We seek to compose a sample of hundreds of confidently identified SPB stars detected in {\it Gaia\/} Data Release\,4 (DR4) and verified using 
   Transiting Exoplanet Survey Satellite (TESS) photometry.}
   {
   Significant frequencies were extracted from the TESS light curves using a standard pre-whitening method. 
   We removed combination, harmonic, and instrumental frequencies and checked for rotational modulation and eclipsing binaries. To confirm the SPB nature of the stars, we required at least three independent frequencies in the g-mode frequency regime and a dereddened {\it Gaia\/} DR4 colour of $G_\mathrm{BP}-G_\mathrm{RP} < -0.05$.}
   {In total, we identified 597 genuine SPB stars with at least three oscillation modes and placed them in the {it Gaia\/} DR4 colour-magnitude diagram. We estimated their interior rotation rate from a linear regression model and, where possible, the surface rotation rate from rotational modulation. 
   Our sample of SPB pulsators with at least three mode frequencies and having an estimate of the internal rotation rate is an order of magnitude larger than current samples in the literature.}
   {}


   \titlerunning{New slowly pulsating B stars from {\it Gaia\/} DR4}

   \maketitle
   \nolinenumbers

\section{Introduction}
Time-domain space-based photometry opened up the entire Hertzsprung-Russell diagram (HRD) to the method of asteroseismology 
\citep{Aerts2021,Kurtz2022}. Asteroseismic modelling has been applied to hundreds of sun-like dwarfs \citep{Chaplin2014,GarciaBallot2019}
and tens of thousands of red giants \citep{Chaplin2013,HekkerJCD2017,Stello2022}. 
The new branch of gravito-inertial asteroseismic modelling of moderate and fast rotating pulsators \citep{VanReeth2016,Ouazzani2017,Ouazzani2019} 
has also been used for hundreds of main-sequence F-type stars \citep{GangLi2020,Mombarg2024,Fritzewski2024b,GangLi2026}.
Modelling applications to compact pulsators \citep{Corsico2019}, pre-main-sequence pulsators \citep{Zwintz2014}, and OBA-type massive main-sequence pulsators remain limited to samples of a few tens \citep{Bedding2020,Bowman2020,Vanrespaille2026,Eze2026}. 
This is largely due to lack of proper mode identification, particularly in fast rotators with centrifugal deformation \citep{Rieutord2024}. 

Intermediate- and high-mass stars offer many opportunities for asteroseismology
\citep{AertsTkachenko2024}. They experience moderate to fast equatorial rotation velocities throughout the main-sequence \citep{Aerts2025-AM}. Within this category, the
class of the slowly pulsating B- (SPB) stars, covering masses from approximately 2.5 to 9\,M$_\odot$,  
is of particular interest thanks to their multiple low-degree low-frequency
gravity-(g-) or gravito-inertial-(gi-) modes of high radial order
\citep{DeCatAerts2002,Papics2017,Aerts2021-GIW}. 
Yet these stars remain underrepresented when it comes to inferences about their internal structure and rotation. So far, asteroseismic modelling based on fitting identified g- or gi-modes from has only been done for an ensemble of 26 such pulsators by \citet{Pedersen2021,Pedersen2022} based on 4-year \emph{Kepler} light curves \citep{Borucki2010}. 
Using the method of \citet{Takata2020}, \citet{Pereira2024} and de Melo et al.\ (subm.) deduced essential properties, including the near-core rotation frequency, for 14 and 38 SPB stars based on light curves 
from the 
K2 mission \citep{Howell2014} 
and the Transiting Exoplanet Survey Satellite 
\citep[TESS,][]{Ricker2015}, respectively. 
In total, fewer than 100 SPB stars have been seismically characterised. 

In this {\it Letter\/} we use TESS and {\it Gaia\/} Data Release 4 \citep[DR4][]{Brown2016,Brown2026} photometry to increase the sample of SPB stars with good asteroseismic potential. We compose a sample of several hundred homogeneously characterised SPB stars 
to deduce distributions of various pulsation and rotation properties and facilitate future ensemble asteroseismic modelling of this class of B-type pulsators.

\section{Sample selection}

We considered two samples observed by both {\it Gaia\/} and TESS:
\begin{enumerate}
\item 
The first sample consists of 377 gravity-mode pulsators more massive than 2.5\,M$_\odot$ studied by \citet[][their Fig.\,5]{Aerts2025-AM}.
These stars were discovered to be non-radial main-sequence pulsators from {\it Gaia\/} DR3 light curves \citep{DeRidder2023}. 
Subsequently, \citet{HeyAerts2024} confronted their two dominant frequencies in the sparse {\it Gaia\/} DR3 light curves with the high-precision light curves assembled during the first 26 sectors of the TESS mission. 
\citet{Aerts2025} estimated their internal rotation frequency from an asteroseismic regression recipe, from which \citet{Aerts2025-AM} deduced their equatorial rotation velocity. Hereafter, this sample of 377 SPB stars is called DR3-TESS. 

\item 
The second sample consists of 953 SPB candidates distilled from the {\it Gaia\/} DR4 variability classification by \citet{DR4-DPACP-258} with at least 40 data points in their epoch photometry. This requirement was adopted by \citet{DeRidder2023} and, since that study eventually led to the DR3-TESS sample, we also impose it here as criterion for the DR4 SPB candidates. 
While the training set adopted by \citet{DR4-DPACP-258} considered more than 800 definition stars, it was assembled from a variety of sources that treated the variability in an inhomogeneous way. This training set may therefore contain many impurities. Moreover, the SPB-type nature of these candidates has not yet been confirmed from high-cadence space photometry. We take up this test as their pulsational nature is less secure than for the DR3-TESS sample. 
Since four of the 953 SPB candidates already occur in DR3-TESS, 
we did not include them in this second sample, which we call DR4-TESS.
\end{enumerate}

While DR3-TESS contains 377 {\it Gaia}-discovered TESS-confirmed SPB stars, their 
selection relied on their two dominant independent frequencies \citep{HeyAerts2024} and 
their published inferred properties assume the dominant mode to be a dipole prograde gi-mode \citep{Aerts2025,Aerts2025-AM,MombargMathis2026}. 
However, just as for the newly classified DR4-TESS SPB candidates, their TESS light curves had not yet been subjected to detailed frequency extraction for future detailed asteroseismic modelling. 
In order to bring the two samples onto equal footing in terms of 
their TESS light curve analysis, and construct a large sample of SPB stars for further interpretation of all their detected modes, we analyse all available TESS photometry of all the 1326 DR3-TESS and DR4-TESS stars.

\section{TESS light curve analysis}

To check if the original selection of the two samples is still consistent for the updated DR4 and TESS light curves, we checked if the dominant frequency in the DR4 \texttt{$vari\_classifier\_feature$} table \citep{DR4-DPACP-258} 
matches a frequency in the TESS data to within 0.1 d$^{-1}$, as explained in Appendix \ref{app:fdom_matching_Gaia_TESS}.

For our current work, we go beyond matching one or two frequencies to achieve an SPB sample with high purity. We searched for multiperiodic SPB-type variability in the abundant TESS data. 
To confidently identify genuine SPB stars in both the DR3-TESS and DR4-TESS samples, we required at least three significant resolved independent signals in the g-mode frequency regime. 
This criterion was already found to be an optimal selection and classification method for {\it Kepler\/} space photometry \citep{Debosscher2011}, leading to high-fidelity sample selections of g-mode pulsators \citep{Tkachenko2013,VanReeth2015,Papics2017,Pedersen2021}.

\subsection{Extracted TESS light curves and iterative pre-whitening}

We took the light curves from the Science Processing Operations Center (SPOC) pipeline \citep{Jenkins2016} where available. Otherwise, we used on TESS-SPOC \citep{Caldwell2020} or, if neither is available, the TESS-\emph{Gaia} light curve \citep[TGLC,][]{Han2023}. 
For the DR3-TESS (DR4-TESS) sample, we have TESS light curves for all of them (927 out of 949). SPOC data is available for 4 (88) stars, TESS-SPOC for 87 (402) of the remaining stars, and TGLC for the final 286 (436). 

To extract all significant frequencies in the light curves, we used the iterative pre-whitening procedure of {\tt STAR SHADOW} \citep{Ijspeert2024}, adapted for asteroseismic applications by \citet{Vanrespaille2026}.
We applied the code with strict significance criteria adopted to our science case. First, each extracted frequency had to improve the Bayesian Information Criterion of the sinusoidal model by at least 10, following \citet{Kass1995}. Secondly, we demanded a high signal-to-noise  ratio (SNR) and stopped the pre-whitening once a candidate frequency failed to meet this threshold. The required SNR was calculated for each light curve as $\mathrm{SNR_{min}} = 1.201 \sqrt{1.05 N_\mathrm{p} + 7.184}$ with $N_\mathrm{p}$ the number of data points \citep{BaranKoen2021}. As suggested by \citet{BaranKoen2021}, $\mathrm{SNR_{min}}$ was raised by 0.25 for TESS light curves featuring a long gap.

From our frequency analyses of DR3-TESS, we found 178 stars with fewer than three extracted significant frequencies, including 40 that did not have any significant frequencies at all using our strict stopping criterion. For the DR4-TESS sample, we found 239 stars with fewer than three, of which 47 do not have any significant frequencies at all. Two stars with TGLC light curves (TIC\,200212433 and TIC\,57378809) have frequencies with unreasonably high amplitudes 
and were therefore discarded from the sample.

The number of significant frequencies per number of sectors for all SPB candidates can be seen in Fig.\,\ref{fig:freq_per_sector_SPB}. The frequency and amplitude distributions for stars with fewer than or at least four sectors are shown in Fig.\,\ref{fig:freq_amp_per_sectors_overview}.

\subsection{Removing combination, harmonic, and instrumental frequencies}

All combination and harmonic frequencies were removed to ensure we only took g-mode frequencies into account when we demand at least three significant independent signals to identify the SPB stars. We modified two of the criteria described in \citet{VanBeeck2021} to hunt for combination frequencies. First, we used a criterion for daughter frequencies:
\begin{equation}
\label{condition}
    \left| \nu_\mathrm{daughter} - \nu_\mathrm{comb} \right| \leq \max(\Re, \alpha \sqrt{\sigma_{\nu_\mathrm{daughter}}^2 + \sigma_{\nu_\mathrm{comb}}^2})\, ,
\end{equation}
with $\nu_\mathrm{daughter}$ a potential daughter frequency, $\nu_\mathrm{comb} = n_1 \nu_\mathrm{parent,1} + n_2 \nu_\mathrm{parent 2}$ the combination frequency of two potential parent frequencies, $\Re$ the Rayleigh limit defined as the inverse of the total time base of the light curve, and $\alpha = 4$ an error scaling factor introduced to compensate for the underestimation of the uncertainties. For the combination frequencies, an additional criterion was applied for the phase of the daughter frequency:
\begin{equation}
    \Phi - \sigma_\Phi \leq k \frac{\pi}{2} \leq \Phi + \sigma_\Phi\, ,
\end{equation}
with 
$\Phi = \phi_\mathrm{daughter} - \phi_\mathrm{comb}$ and 
$k \in \{-4,-3,\ldots,4\}$. We removed combination frequencies up to second order. If two frequencies were closer than the frequency resolution, only the highest amplitude peak was kept. 

Using a similar frequency condition as in Eq.\,(\ref{condition}), we searched for parent frequencies with at least two significant harmonics. These parent frequencies were tagged as related to rotational modulation or eclipsing binarity and these frequencies were not taken into account in the further analysis, together with all the daughter harmonics and combination frequencies. We then manually inspected the light curves folded over the tagged frequencies for eclipses and discovered 12 clear eclipsing binaries. Their phase-folded light curves can be found in Fig.\,\ref{fig:binaries}.

Aside from the harmonics and combination frequencies, we also removed any instrumental frequencies from TGLC light curves within 
one $\Re$ of 0.92, 1, 2 and 3\,d$^{-1}$. 
Frequencies around 1, 2, and 3\,d$^{-1}$ can be associated with Earth's rotation and those around 0.92 d$^{-1}$ with the 1\,d$^{-1}$ frequency shifted by the 13.7\,d orbit of TESS. To ensure our frequencies lie in the g-mode frequency regime, we only take frequencies in the [0.172,\,5]\,d$^{-1}$ interval into account. For the DR3-TESS (DR4-TESS) sample, we then distilled 325 (840) unique multiperiodic stars with at least one significant g-mode frequency in their TESS light curve.


\subsection{Genuine SPB stars}

To ensure we only have genuine SPB pulsators, we required that there are at least three significant independent frequencies in the g-mode regime. Thus, frequencies that are harmonics, combinations, or instrumental frequencies are excluded, together with parent frequencies that have at least two harmonics. 
The SPB pulsators with a high number of mode frequencies are primarily those with a light curve with more than 3 TESS sectors. 

We plot two example, one genuine and one unconfirmed SPB star, light curves and their frequency analyses in Figs.\,\ref{fig:example_lc1} and \ref{fig:example_lc2}. 
The frequency and amplitude distributions for the three different light curve pipelines are shown in Fig\, \ref{fig:freq_amp_per_pipeline_filtered}. The range of their dominant frequencies is [0.2, 3.4] d$^{-1}$, which agrees with the ranges in \citet{Aerts2023}. 
To then ensure our sample contains only OB-type stars, we required that their dereddened $G_{BP} - G_{RP}$ from {\it Gaia\/} is smaller than -0.05. If available, we used the colours of the ESP-HS pipeline, otherwise, we used those from the GSP-Phot pipeline \citep{Creevey2023,Fouesneau2023}. This removed another 11 (eight) of the remaining candidates from the DR3- (DR4-)TESS sample. The final number of confirmed SPB stars is 597, with 124 originating from the DR3-TESS sample (32\% of this original sample) and 473 from DR4-TESS (51\% of this original sample). Heatmaps of the two samples are visible in Fig.\,\ref{fig:freq_per_sector_SPB}. Here, it is clear that only a high number of frequencies can be found if enough sectors are available. This indicates that the amount of TESS sectors available is still the strongest limiting factor in identifying these SPB stars.

\subsection{Position in the colour-magnitude diagram} \label{sec:colour_magnitude_diagram}

\begin{figure}
    \centering
    \includegraphics[width=\linewidth]{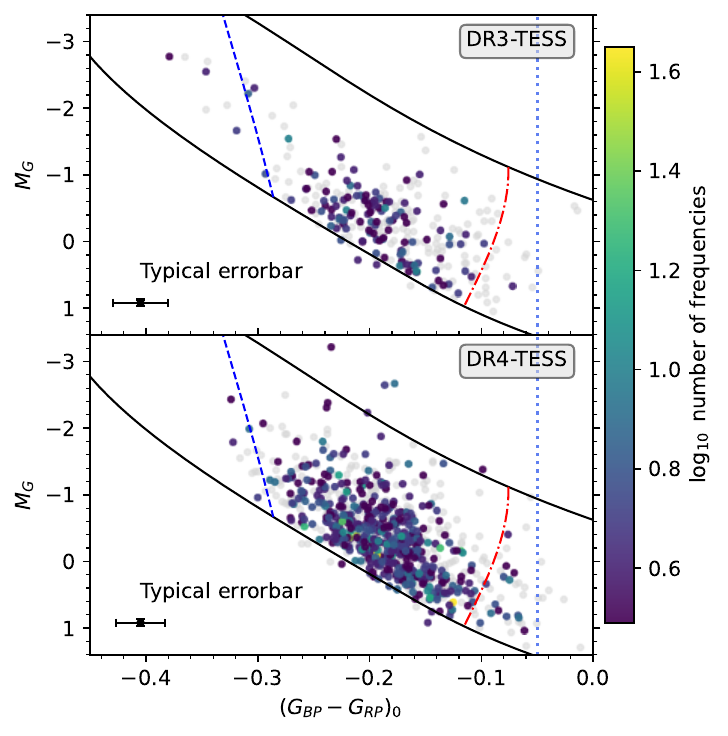}
    \caption{Colour magnitude diagrams of the genuine SPB stars colour-coded according to their number of independent frequencies in the g-mode frequency regime. Original candidates that do not meet the required conditions are shown in grey. Black, blue, and red lines show the theoretical instability strip. The dotted line indicates our colour cut of dereddened $G_{BP} - G_{RP} < -0.05$.}
    \label{fig:CMD_combined}
\end{figure}

We used the ESP-HS and the GSP-Phot pipeline to place the SPB stars in the colour-magnitude diagram (CMD) in Fig.\,\ref{fig:CMD_combined}. For comparison, we overlay the theoretical instability strip, adapted from \citet{Fellay2026PhD}. Mode stability was calculated with the non-adiabatic oscillation code MAD \citep{Dupret2001,Dupret2002}, as detailed in Appendix\,\ref{sec:apx_Theo_SPB_IS}. The SPB stars in our sample fall within the predicted instability strip, with a few exceptions. These may be explained by uncertainties in the {\it Gaia\/} colour or by higher stellar metallicity than used to compute the strip.
From the perspective of the position in the CMD we find that our selection criteria are conservative as the distributions in the CMD of all stars and of genuine SPB pulsators are equal. A Kolmogorov-Smirnov test within our adopted colour range has a p-value of 0.15 (0.81) for the colour, and 0.92 (0.51) for the magnitude of the DR3-TESS (DR4-TESS) sample.






\section{Rotational properties}

\begin{figure}[t]
    \centering
    \includegraphics[width=0.9\linewidth]{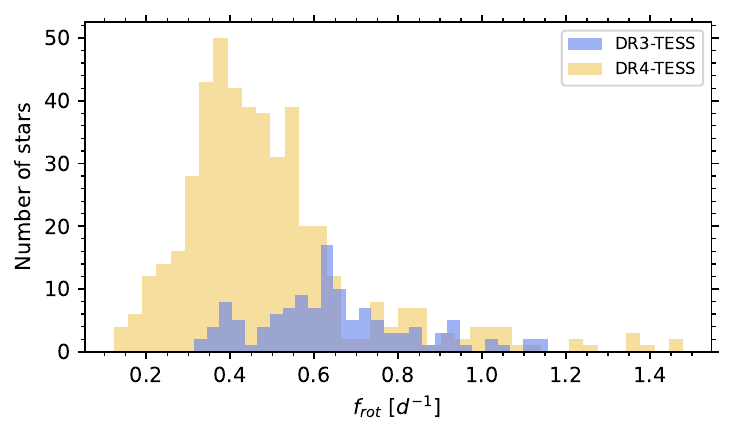}
    \caption{Distribution of the near-core rotation frequency estimate for the 597 genuine SPB stars (see text for explanation).}
    \label{fig:frot}
\end{figure}

\begin{figure}[t]
    \centering
    \includegraphics[width=0.9\linewidth]{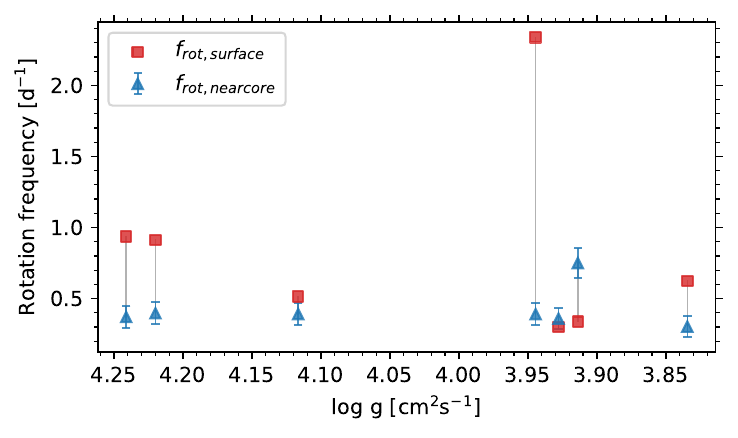}
    \caption{Near-core and surface rotation frequency plotted versus gravity for the seven genuine SPB pulsators with such measurements from our prewhitening analyses.}
    \label{fig:diff_frot}
\end{figure}

A linear relation between the near-core rotation frequency $f_\mathrm{rot}$ and the dominant g-mode frequency $f_\mathrm{dom}$ in main-sequence pulsators was established by \citet{Aerts2025}. This relation was mainly deduced from F-type  $\gamma\,$Doradus ($\gamma\,$Dor) stars  pulsating in dipole g-modes. Appendix\,\ref{app:frot_fdom_fitting} presents a new relation to predict $f_\mathrm{rot}$ from $f_\mathrm{dom}$ in SPB stars without known mode identifications.
The resulting $f_\mathrm{rot}$ distributions of our two samples are shown in Fig.\,\ref{fig:frot}. 
The kernel density of the DR3-TESS stars peaks at a higher $f_\mathrm{rot}$ than the one of the DR4-TESS sample because these
stars lie nearer the zero-age main-sequence (see Fig.\,\ref{fig:CMD_combined}), where higher $f_\mathrm{dom}$ are observed as shown in Fig.\,\ref{fig:HRD_dom_freq_DR4}. 
Our linear regression model consequently predicts a higher $f_\mathrm{rot}$ for stars closer to the ZAMS, 
in line with the well-known slow-down observed for 
the intermediate-mass $\gamma$\,Dor and massive $\beta$\,Cep pulsators \citep{Aerts2025-AM,Vanrespaille2026}. 

Figure\,\ref{fig:diff_frot} shows $f_\mathrm{rot}$ for the seven SPB stars where we also detected rotational modulation. 
Most of these stars display radial differential rotation 
of similar levels found for other B-type pulsators with secured rotationally split multiplets
\citep{Triana2015,Vanrespaille2026}. This is unlike the internal rotation of the lower-mass 
$\gamma$\,Dor pulsators \citep[][Fig.\,6]{Aerts2021}. The faster surface than near-core rotation for several SPB stars
may be explained by angular momentum tranport by internal gravity waves \citep{Rogers2015} and/or interactions with a binary companion \citep{Kallinger2017,Vanrespaille2026}. 


\section{Conclusions}

We have confirmed the SPB-type nature of 597 
stars with high confidence from combined {\it Gaia\/} DR4 and TESS data analysis of 1326 candidates. 
Using iterative pre-whitening, we extracted all significant frequencies and removed any combination, harmonic, and instrumental frequencies. 
To unambiguously identify SPB stars within the two samples, we required a minimum of three independent frequencies in the high-order g-mode frequency regime and a dereddened {\it Gaia\/} colour of $G_\mathrm{BP}-G_\mathrm{RP} < -0.05$. Our 597 genuine SPB stars lie within, or very close to, the theoretical SPB instability strip. 
We estimated the near-core rotation frequency for these 597 SPB stars, which constitutes a more than 20-fold increase for
such pulsators with more than 2 mode frequencies compared to what was available in the literature.


This large new SPB catalogue of almost 600 pulsators will be scrutinised further by modelling a maximum number of their modes yet to be identified
in terms of the mode geometry, following methodology as used by \cite{Pedersen2021} and \citet{Pedersen2022a}. This will enable
population-level asteroseismic results for SPB stars. 
Some noteworthy use cases of our catalogue include 
establishing mass, convective core mass, and age distributions. Further constraining differential rotation 
from rotationally split modes and from surface rotation rates 
for most of the genuine SPB stars will offer strong observational calibration means for stellar evolution models of B stars.


\begin{acknowledgements}
This work has made use of data from the European Space Agency (ESA) mission
{\it Gaia} (\url{https://www.cosmos.esa.int/gaia}), processed by the {\it Gaia}
Data Processing and Analysis Consortium (DPAC,
\url{https://www.cosmos.esa.int/web/gaia/dpac/consortium}). Funding for the DPAC
has been provided by national institutions, in particular the institutions
participating in the {\it Gaia} Multilateral Agreement.
MV, CA, and PH acknowledge financial support from the European Research Council (ERC) under the Horizon Europe programme (Synergy Grant agreement N°101071505: 4D-STAR). While partially funded by the European Union, views and opinions expressed are however those of the author(s) only and do not necessarily reflect those of the European Union or the European Research Council. Neither the European Union nor the granting authority can be held responsible for them. 
CA, DJF, and LF acknowledge financial support from the Flemish Government under the long-term structural Methusalem funding program by means of the project SOUL: Stellar evOlution in fUll gLory, grant METH/24/012 at KU Leuven. 
PH, JDR, and CA are supporteed by the BELgian federal Science Policy Office (BELSPO) through PRODEX grants for {\it Gaia}.  
CA, PH, and DJF received funding from the Research Foundation Flanders (FWO) under grant G051626N. 
\end{acknowledgements}

\bibliographystyle{aa}
\bibliography{Aerts.bib}

\begin{appendix} 

\section{DR4 dominant frequency match} \label{app:fdom_matching_Gaia_TESS}

\begin{figure}[t]
    \centering
    \begin{subfigure}{\linewidth}
        \centering
        \includegraphics[width=\linewidth]{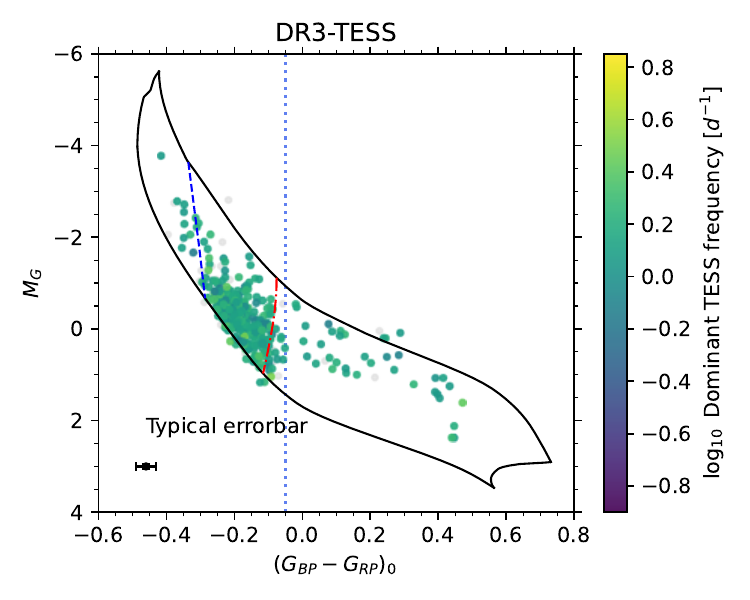}
        \label{fig:cmd_DR3_2}
    \end{subfigure}

    \begin{subfigure}{\linewidth}
        \centering
        \includegraphics[width=\linewidth]{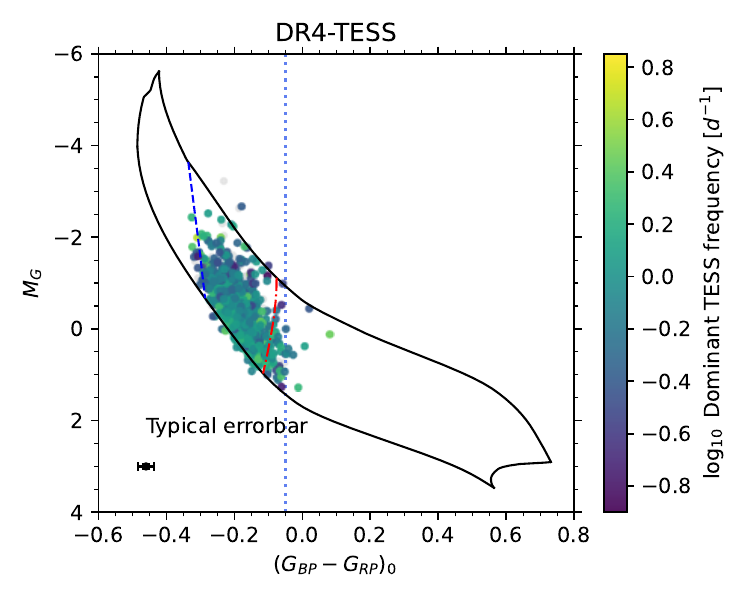}
        \label{fig:cmd_DR4_2}
    \end{subfigure}
    \caption{Colour magnitude diagrams of all SPB candidates from the dominant frequency test with their dominant TESS frequency. The theoretical instability strip is indicated as in Fig.\,\ref{fig:CMD_combined}. The candidates that do not have any matching frequency are indicated in gray.}
    \label{fig:colour_magnitude_2}
\end{figure}

To check if the original selection of the two samples is still consistent for the updated DR4 and TESS light curves, we checked if the dominant frequency in DR4 matches a frequency in the TESS data to within 0.1 d$^{-1}$. This was the procedure adopted by \citet{HeyAerts2024} to select the candidate pulsators that ended up in DR3-TESS. Applying this test to the DR4 light curves for both the DR3-TESS and DR4-TESS samples as a sanity check, we find that 332 out of 377 (88\%) and 798 of the 949 (84\%) of the sources have a proper frequency match, respectively. 
The CMD of the samples obtained from demanding this dominant {\it Gaia\/} DR4 frequency to occur among the extracted TESS frequencies, is shown in Fig.\,\ref{fig:colour_magnitude_2}. We see that only a few stars in these samples fall outside the theoretical instability strip. Several stars from DR3-TESS disobey the colour range expected for SPB stars, as already discussed in \citet{DeRidder2023}.

\section{Theoretical instability strips}\label{sec:apx_Theo_SPB_IS}
The theoretical instability strip presented in Sect.\,\ref{sec:colour_magnitude_diagram} was determined by computing non-adiabatic mode stability with MAD \citep{Dupret2001,Dupret2002} for a grid of non-rotating stellar models calculated with the code CLES \citep{Scuflaire2008a}. The predicted strip is particularly sensitive to the metallicity and used opacity tables. For this comparison, we used a solar-metallicity reference grid with $Z=0.015$, the AGSS09 abundance mixture \citep{Asplund2009}, OPAL opacities \citep{Iglesias1996} and we did not consider the impact of rotation. For these evolutionary tracks, a step overshooting of $0.2$ was chosen and no supplementary diffusion was included. 

\begin{figure}[t]
    \centering
    \includegraphics[width=\linewidth]{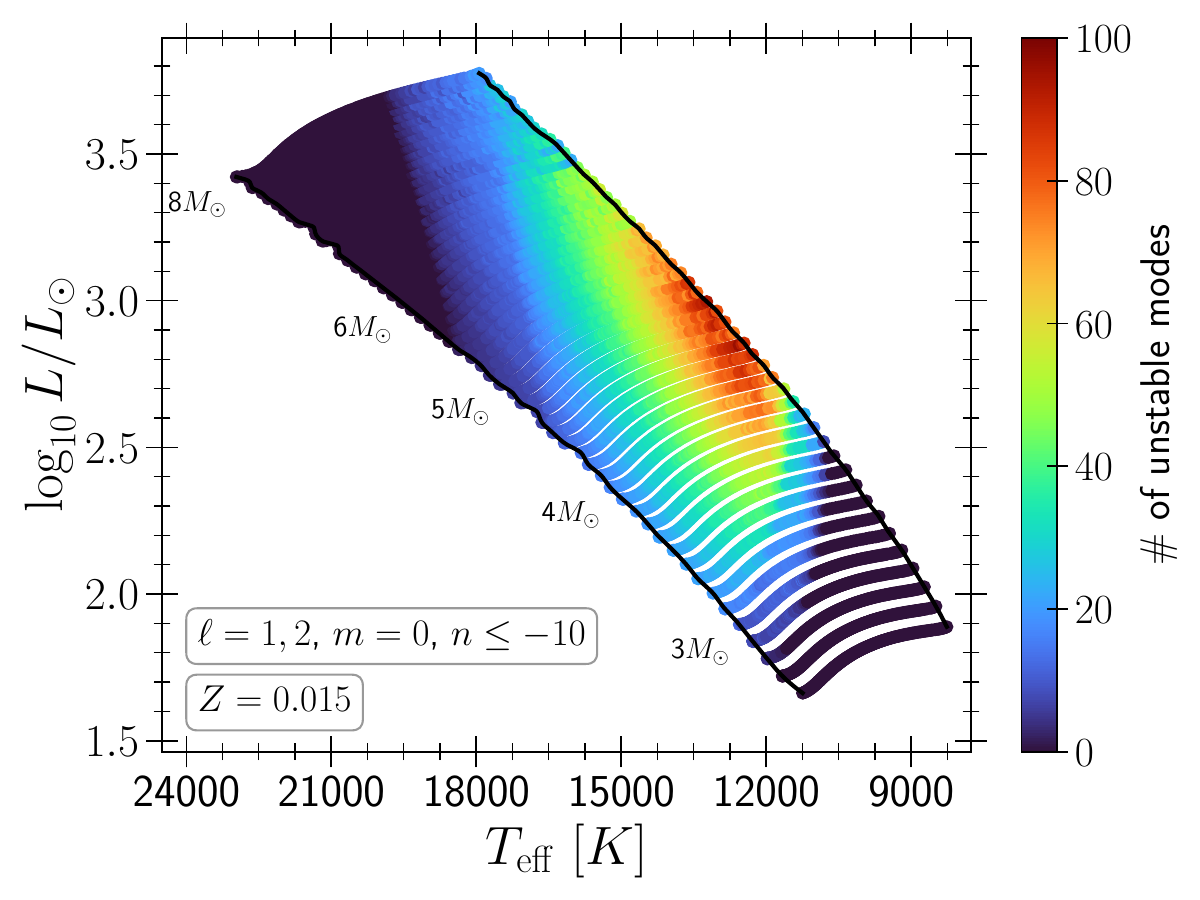}
    \caption{Instability strip in the Hertzsprung-Russell diagram for $\ell=1$ and $\ell=2$ modes. The colour code gives the amount of modes theoretically excited in each model.}
    \label{fig:HRD_theoretical_SPB}
\end{figure}

Figure\,\ref{fig:HRD_theoretical_SPB} shows the resulting instability strip for the $\ell=1$ and $\ell=2$ modes in the Hertzsprung-Russell diagram for models with masses of $2.5$--$8.0\,M_\odot$. The contours drawn from these theoretical data were converted to a \emph{Gaia} colour-magnitude diagram using the bolometric corrections of \citet{Chen2019}.

\section{Estimating near-core rotation frequency from dominant g-mode frequency} \label{app:frot_fdom_fitting}

\begin{figure}[t]
    \centering
    \includegraphics[width=\linewidth]{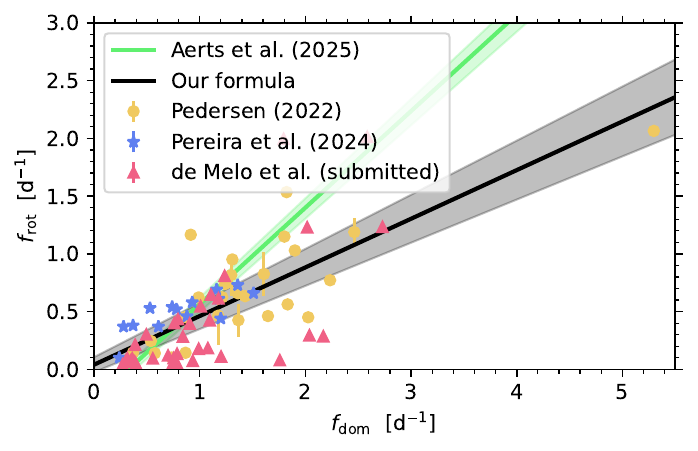}
    \caption{The reported dominant pulsation frequency and rotation frequency of 76 SPB stars in the literature. The black line shows our linear fit and the green line the fit obtained by \citet{Aerts2025}. }
    \label{fig:frot_fdom_fit}
\end{figure}

A linear relation between the frequency of the dominant g-mode pulsation $f_\mathrm{dom}$ and the near-core rotation frequency $f_\mathrm{rot}$ measured from period spacing patterns was established by \citet{Aerts2025}. They used a sample of hundreds of main-sequence pulsators in the literature with a dominant pulsation identified as a prograde dipole mode to obtain the relation
\begin{equation}
    f_\mathrm{rot} = 0.836^{+0.023}_{-0.027}\,f_\mathrm{dom} - 0.272^{+0.041}_{-0.035}\,\mathrm{d}^{-1}
    \label{eq:fdom_frot_fit_A25}
\end{equation}. 
They restricted their fit sample to those pulsators with a dominant prograde dipole mode, which is known to be the dominant mode identity in approximately 90\% of the intermediate-mass $\gamma$\,Doradus ($\gamma$\,Dor) stars \citep{GangLi2020}. 

The sample used to obtain Eq.\,\ref{eq:fdom_frot_fit_A25} is heavily dominated by $\gamma$\,Dor stars, hence this fit formula may be inaccurate to SPB stars. Moreover, the mode identifications of 26 SPB stars by \citet{Pedersen2021} indicate that it is common for SPB stars' dominant frequency to not belong to a prograde dipole mode. Since we do not yet know the identity of the dominant mode of the stars in our new sample, we seek a more general relation between $f_\mathrm{rot}$ and $f_\mathrm{dom}$. This allow for the uncertainty due to the unknown mode identity to propagate to the error on $f_\mathrm{rot}$ thanks to increased errors on the fit parameters. 

We leveraged recently obtained measurements of $f_\mathrm{rot}$ and $f_\mathrm{rot}$ to establish our new relation. We took 26 SPB stars with updated $f_\mathrm{rot}$ constraints from 4-year long \emph{Kepler} light curves from \citet{Pedersen2022}, 14 SPB stars from \citet{Pereira2024}, and 36 SPB stars with unique values for $f_\mathrm{rot}$ and $f_\mathrm{rot}$ reported by de Melo et al.\ (subm.). Our new fit is given by
\begin{equation}
    f_\mathrm{rot} = 0.42(5)\,f_\mathrm{dom} - 0.41(7)\,\mathrm{d}^{-1}
    \label{eq:fdom_frot_fit_new}
\end{equation}
and is shown in Fig.\,\ref{fig:frot_fdom_fit} alongside these 76 stars and the relation obtained by \citet{Aerts2025}. This new relation better matches these SPB-stars than that of \citet{Aerts2025}, especially the stars in the sample of \citet{Pereira2024}. It produces smaller estimates for $f_\mathrm{rot}$ for most $f_\mathrm{dom}$ as SPB stars generally have a lower $f_\mathrm{rot}$ than $\gamma$\,Dor stars, while avoiding any negative

\section{Additional figures} 
In this Appendix, we include additional figures discussed in the main text.

\begin{figure}[t]
    \centering
    \begin{subfigure}{\linewidth}
        \centering
        \includegraphics[width=\linewidth]{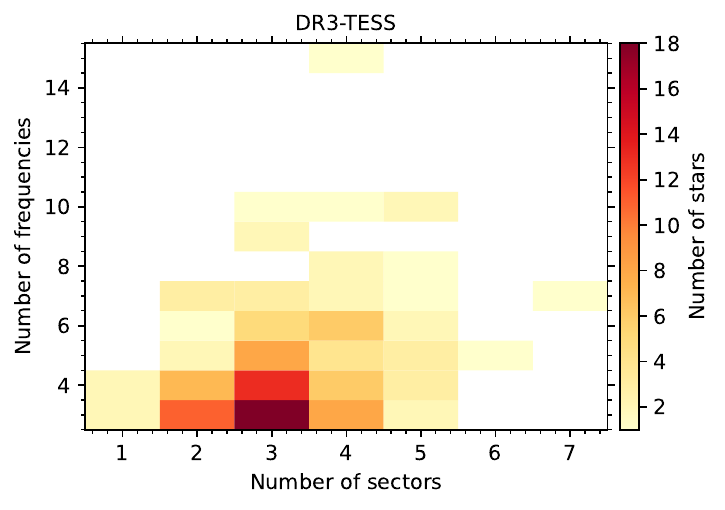}
        \label{fig:freq_per_sector_SPB_DR3}
    \end{subfigure}

    \begin{subfigure}{\linewidth}
        \centering
        \includegraphics[width=\linewidth]{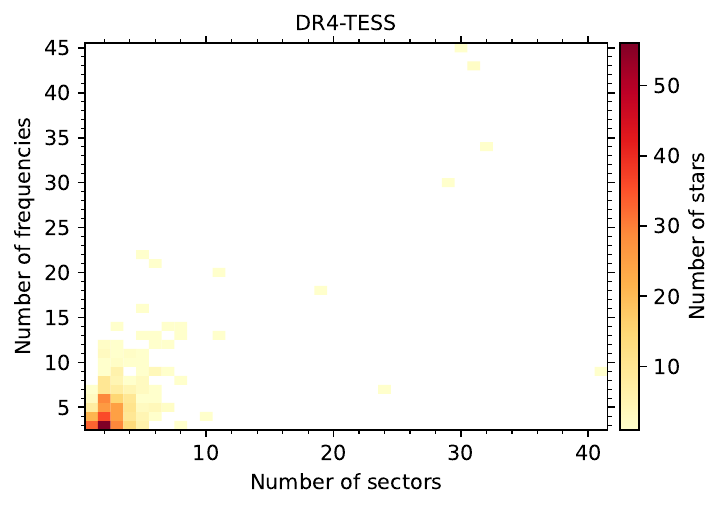}
        \label{fig:freq_per_sector_SPB_DR4}
    \end{subfigure}
    \caption{Heatmap of the number of frequencies and number of sectors of each confirmed SPB of the DR3-TESS and DR4-TESS samples.}
    \label{fig:freq_per_sector_SPB}
\end{figure}

\begin{figure*}[t]
    \centering
    \includegraphics[width=\linewidth]{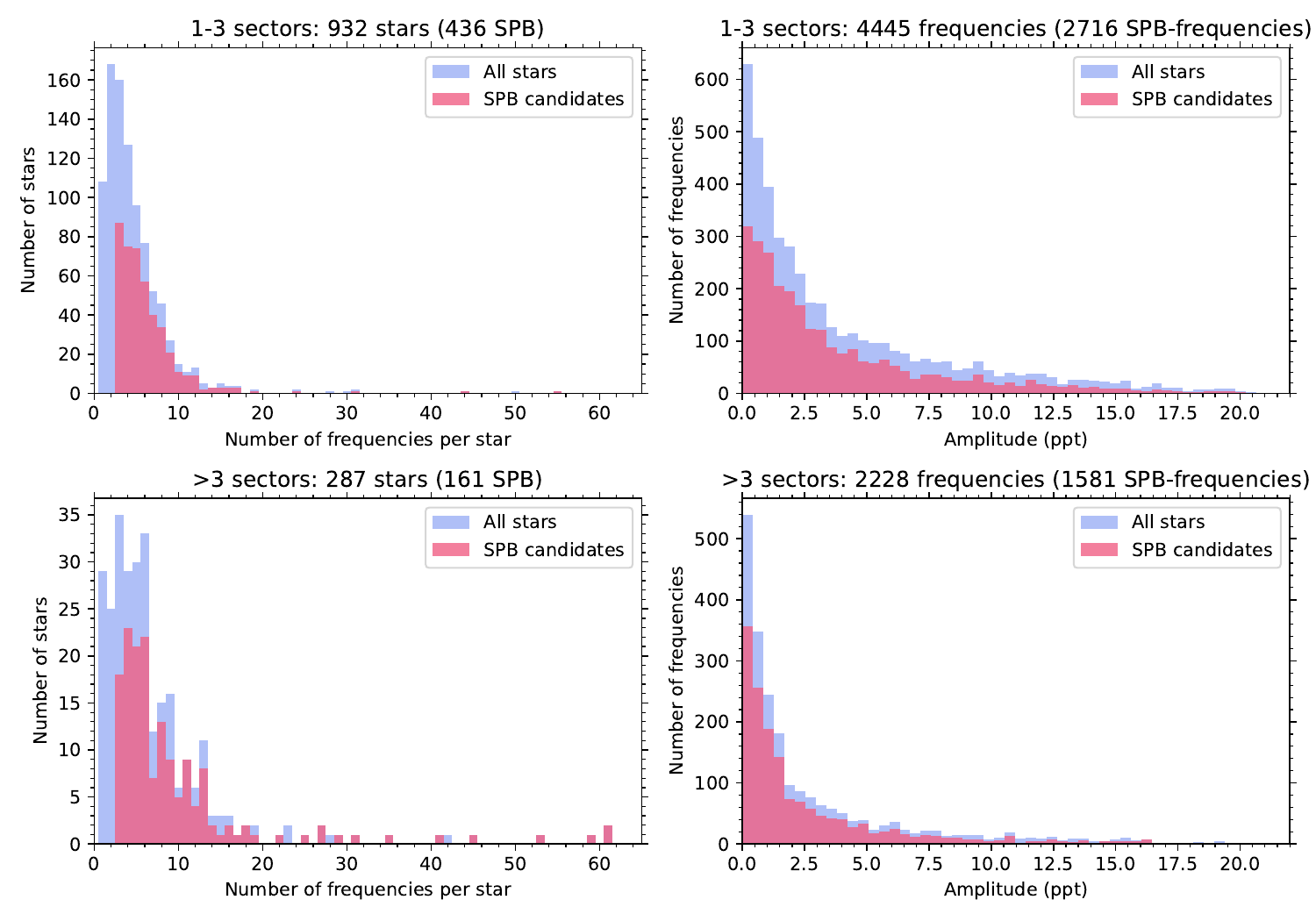}
    \caption{Number of frequencies and amplitude distribution of all the significant frequencies of the candidate SPBs, and the confirmed SPB frequencies of the DR4-TESS sample, for stars with no more or more than three TESS sectors.}
    \label{fig:freq_amp_per_sectors_overview}
\end{figure*}

\begin{figure*}
    \sidecaption
    \includegraphics[width=12cm]{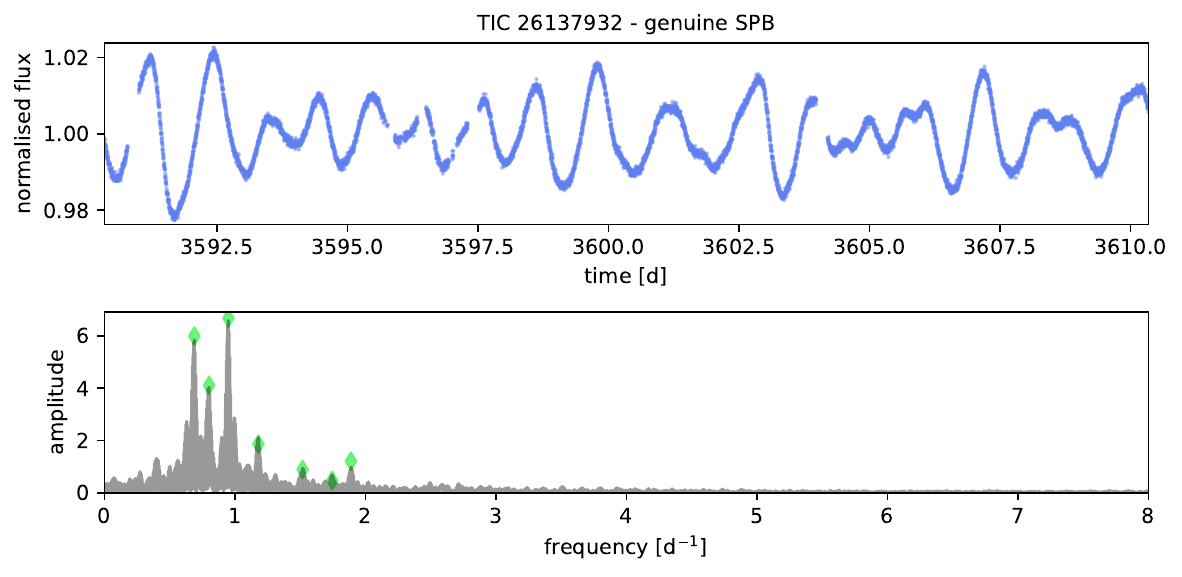}
    \caption{Section of the light curve (top) and Fourier analysis (bottom) of TIC 26137932, which we confirm as a genuine SPB star. Independent extracted frequencies are shown as green diamonds. }
    \label{fig:example_lc1}
\end{figure*}

\begin{figure*}
    \sidecaption
    \includegraphics[width=12cm]{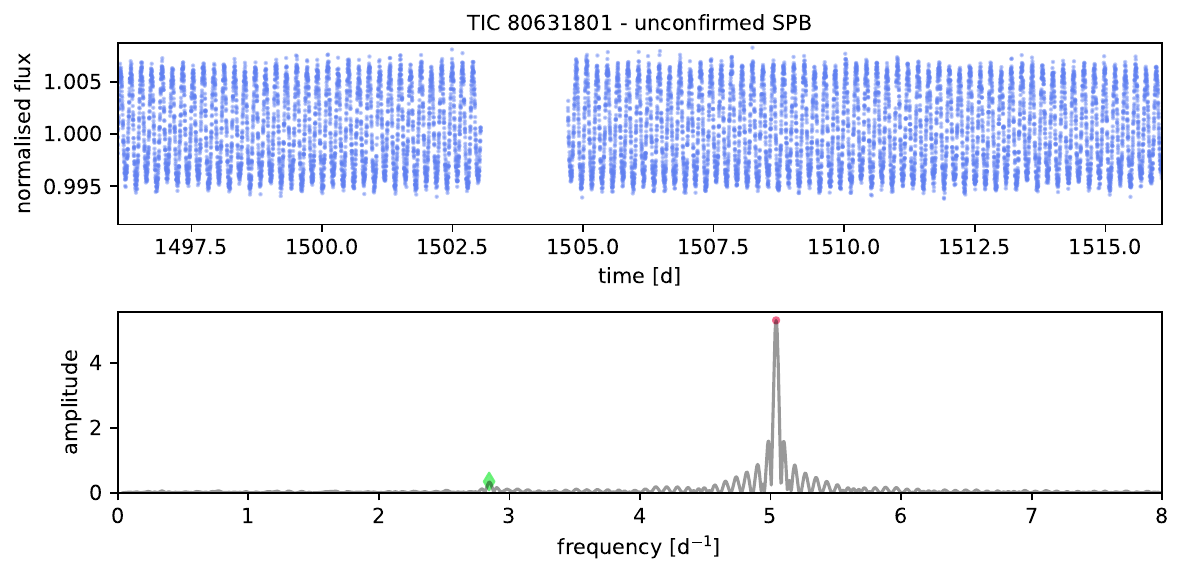}
    \caption{Idem Fig.\,\ref{fig:example_lc1}, but for the unconfirmed SPB candidate TIC 80631801. The red dot highlights a signal that is not independent as its frequency is twice another extracted frequency.}
    \label{fig:example_lc2}
\end{figure*}

\begin{figure*}[t]
    \centering
    \includegraphics[width=\linewidth]{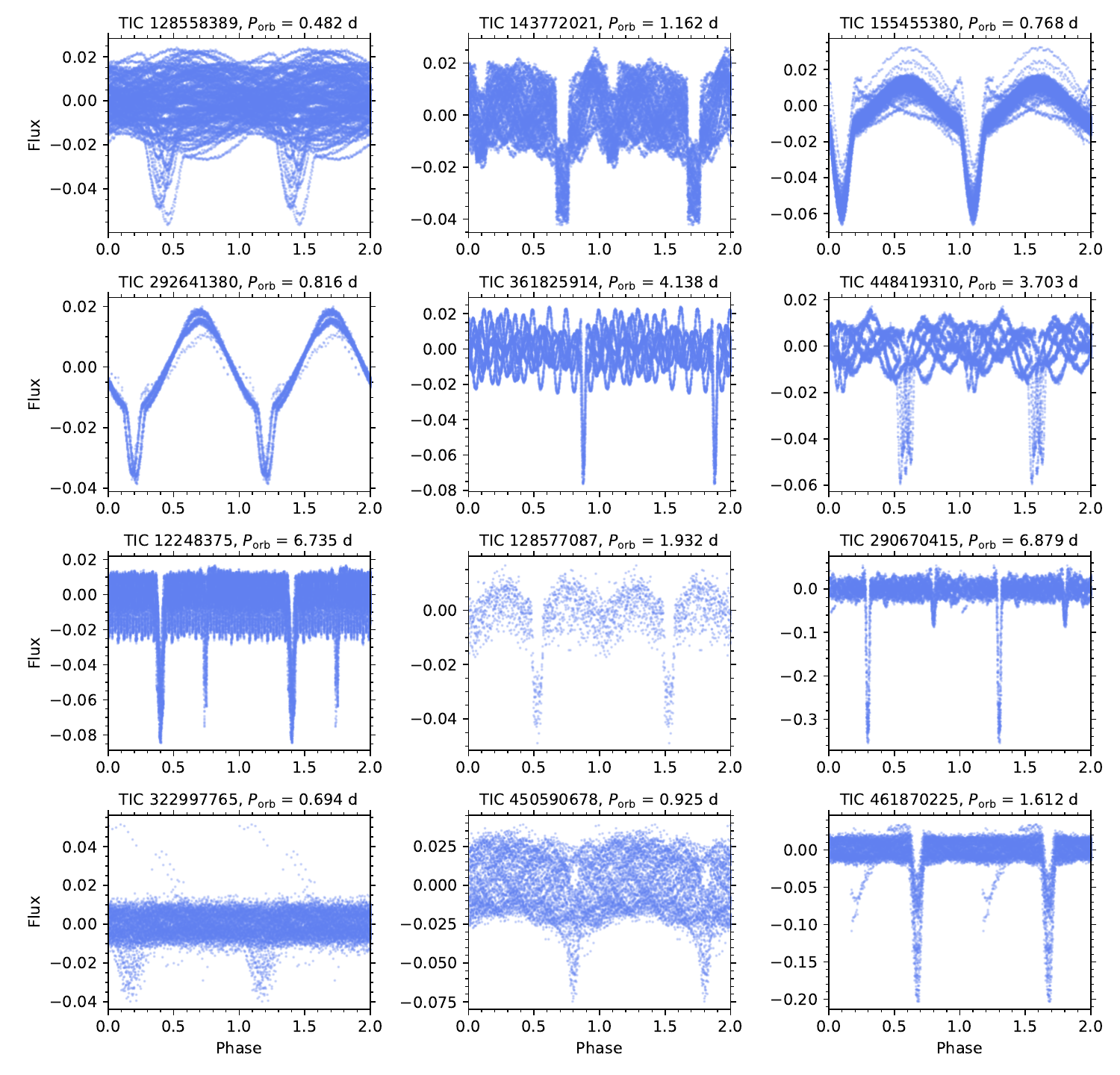}
    \caption{Light curves of the 12 eclipsing binaries in our final sample folded over their orbital period.}
    \label{fig:binaries}
\end{figure*}

\begin{figure*}[t]
    \centering
    \includegraphics[width=0.9\linewidth]{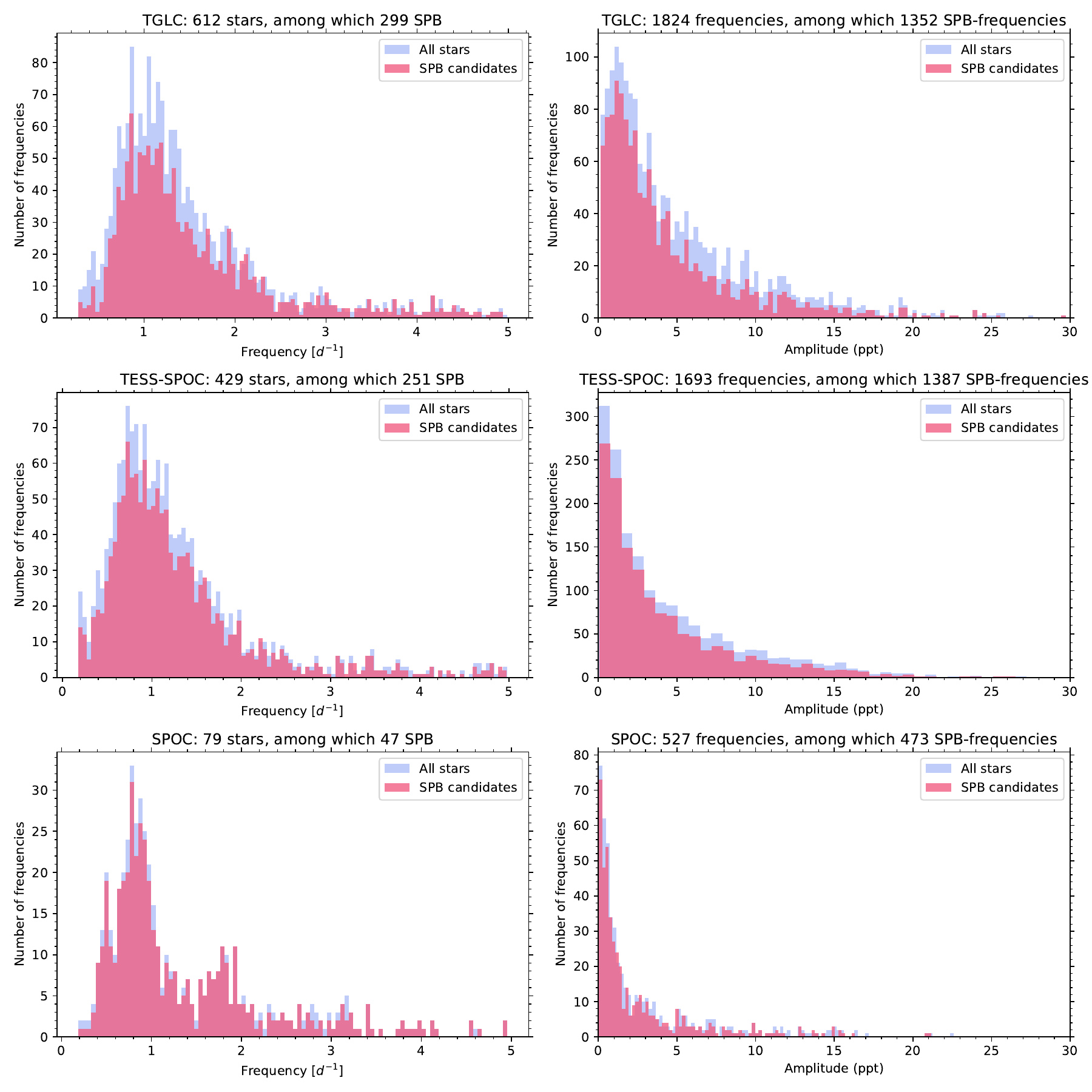}
    \caption{Frequency and amplitude distributions of independent frequencies in all stars and stars in our colour cut from different TESS pipelines.}
    \label{fig:freq_amp_per_pipeline_filtered}
\end{figure*}

\begin{figure}
    \centering
    \includegraphics[width=\linewidth]{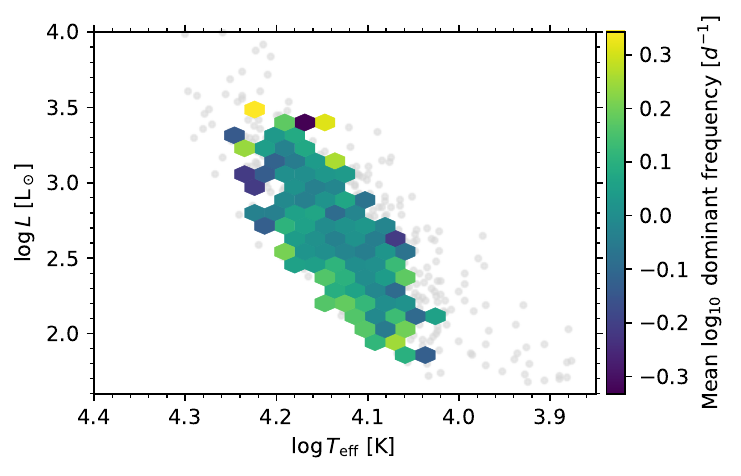}
    \caption{Hertzsprung-Russell diagram coloured by the mean dominant frequency of the 597 confirmed SPBs in each bin. }
    \label{fig:HRD_dom_freq_DR4}
\end{figure}

\section{Electronic tables}\label{apx_elec_tables}

This {\it Letter\/} is accompanied by documented electronic tables available at \url{https://github.com/Mathijs-Vanrespaille/DeSmedt_2026.git} (placeholder). The tables are split into the DR3-TESS and DR4-TESS samples. We provided a table including -among other data- the identifiers, colour data and derived quantities and our classification of each star for both samples. The detailed frequency analysis of each star is also available electronically, including which individual frequencies are considered independent. 



\end{appendix}
 
\end{document}